\documentclass[aps,prb,reprint,showpacs,superscriptaddress]{revtex4-2}

\usepackage{graphicx,lipsum}
\usepackage{bm}
\usepackage[utf8]{inputenc}
\usepackage{amsmath}
\usepackage{float}
\usepackage{amsmath} 
\usepackage{booktabs}
\usepackage{comment}

\usepackage{soul}

\usepackage{xcolor}
\definecolor{lightred}{rgb}{1.0,0.3,0.3}
\definecolor{darkred}{rgb}{.8,0.1,0.0}
 
\newcommand\redout{\bgroup\markoverwith{\textcolor{lightred}{\rule[0.5ex]{2pt}{.7pt}}}\ULon}

\begin{document}
\preprint{APS/123-QED}
	
	\title{Disorder Fluctuations and Domain-Wall Depinning \\ in Magnetic Films with Perpendicular Anisotropy}
		
	\author{E. Angeli}
	\affiliation{Laboratoire de Physique des Solides, Universit\'e Paris-Saclay, CNRS, UMR8502, 91405 Orsay, France.}
	\author{J. Dudas}
	\affiliation{Laboratoire de Physique des Solides, Universit\'e Paris-Saclay, CNRS, UMR8502, 91405 Orsay, France.}
	\author{A. Thiaville}
	\affiliation{Laboratoire de Physique des Solides, Universit\'e Paris-Saclay, CNRS, UMR8502, 91405 Orsay, France.}
	\author{V. Jeudy}
	\email{vincent.jeudy@universite-paris-saclay.fr}
	\affiliation{Laboratoire de Physique des Solides, Universit\'e Paris-Saclay, CNRS, UMR8502, 91405 Orsay, France.}

	\date{\today}
	\begin{abstract}
		
	Disorder is ubiquitous in thin magnetic films and plays a crucial role in the motion of magnetic textures such as domain-wall (DW) and skyrmions. Here, we study theoretically the interplay between DW magnetic texture, disorder fluctuations with different length scale and strength, and thermal activation in DW depinning. Using one-dimensional analytical calculations and two-dimensional Landau–Lifshitz–Gilbert simulations, we reveal the underlying mechanisms of DW-disorder interaction.  Specifically, disorder fluctuations on length scales smaller than the DW width reduce the local DW-disorder interaction and slightly decrease the pinning range, while fluctuations on larger length scales leave both quantities unchanged.
	 We also evidence a crossover between DW collective and individual pinning, when the disorder fluctuation length scale approaches the collective pinning (Larkin) length. Thermal effects are found to have only a modest impact on DW depinning. Our work establishes a quantitative link between DW dynamics and disorder parameters, providing key insights into the origin of pinning in thin magnetic films.  
	\end{abstract}
	
	%
	
	\maketitle
	
\section{Introduction}
Domain walls (DWs) in thin magnetic films are a paradigmatic example of weakly pinned disordered elastic systems, exhibiting universal dynamical behaviors~\cite{lemerle_PRL_1998_domainwall_creep,chauve_2000,jeudy_PRL_2016_energy_barrier,diaz_PRB_2017_depinning}.
At low driving fields, the interplay between weak random pinning disorder, DW elasticity, and thermal activation leads to stochastic avalanches of DW motion~\cite{grassi_prb_2018,ferrero_prl_2017_spatiotemporal_patterns,Durin_prb_2024}. Theoretical models predict universal behavior in the average DW velocity, such as thermally activated creep and depinning, characterized by scaling exponents which aligns well with experimental observations~\cite{lemerle_PRL_1998_domainwall_creep,albornoz_PRB_2021}.
Beyond these universal features, a deeper understanding of DW dynamics requires investigating the microscopic physics of DW-disorder interactions. 

Early theoretical work by Nattermann et al.~\cite{nattermann_prb_1990} suggested that the pinning length $\xi$ depends on both the characteristic length scale of disorder fluctuations $b$ and the DW width $\Delta$. 
%
Recent advancements, moving beyond the elastic line description~\cite{agoritsas_physicaB_12}, have been enabled by theoretical approaches based on the Landau–Lifshitz–Gilbert (LLG) equation~\cite{caballero_PRE_2018,herranen_PRL_2019,guruciaga_JStatMech_2021,skaugen_prl_2022,jeudy_prbl_2026}. These approaches have rather well reproduced experimental field-driven velocity curves, explored DW deformations due to disorder~\cite{guruciaga_JStatMech_2021}, and examined the role of DW internal degrees of freedom in pinned motion~\cite{skaugen_prl_2022}. However, the underlying physics of DW-disorder interactions responsible for these numerical observations remains largely unexplored~\cite{Kaappa_nat_com_2024} from a theoretical standpoint. 

Experimentally, weak pinning is expected to arise from fluctuations in DW energy due to defects in thin films. Spatial inhomogeneities, such as fluctuations in magnetic anisotropy in ultrathin films~\cite{lemerle_PRL_1998_domainwall_creep}, variations in the density of magnetic atoms in diluted magnetic semiconductors~\cite{lemaitre2008}, grain boundaries in polycrystalline materials, or dislocations~\cite{Kaappa_nat_com_2024}, are potential sources of weak DW pinning. However, to the best of our knowledge, no clear correlation between these spatial inhomogeneities and DW pinning has yet been reported in the literature. This gap persists because weak DW-disorder interactions are particularly challenging to investigate experimentally. Sample-to-sample reproducibility requires stringent control of material defects, and the stochastic nature of DW motion, combined with collective effects, means that the set of defects effectively pinning DWs varies between consecutive experiments. 
A new approach to investigating DW-disorder interactions was proposed in Ref.~\cite{jeudy_PRB_2018_DW_pinning}. This method involves analyzing DW velocity curves using a self-consistent description of the creep, depinning, and flow regimes to extract material-dependent parameters~\cite{gehanne_PRR_2020}. A scaling model is then employed to estimate the range and strength of DW-disorder interactions. This analysis has shown that the pinning range is proportional to the DW width across different magnetic materials~\cite{gehanne_PRR_2020,balan_apl_2023}. However, this approach lacks precise theoretical support.

In this paper, we address the DW-disorder interaction for disorder fluctuations of varying range and amplitude. We use a one-dimensional model to analytically explore the interaction between a DW and a bump of magnetic anisotropy. Additionally, we perform two-dimensional finite-difference simulations based on the LLG equation, incorporating disorder, thermal effects, and internal texture effects to generate DW velocity curves. By analyzing these curves using the self-consistent approach and scaling model, we extract variations in the pinning range and strength. The quantitative agreement between the analytical and numerical models for disorder fluctuations below the DW width allows us to discuss the local DW-disorder interaction and to evidence a crossover between collective and individual pinning for low defect concentrations.

\section{Analytical one dimensional model of DW-disorder interaction}
In this section, we analytically evaluate the strength and range of the interaction between infinitely long Bloch wall and localized anisotropy bump (or well), characterized by a flat top (bottom) and linearly varying edges.
	
\subsection	{Geometry and domain wall profile}

To perform the calculations for the 1D model, we adopt the following conventions. The film lies in the $xy$ plane, and the DW is assumed to be straight and aligned along the $y$ direction. Consequently, the wall can only move along the $x$ axis without deformation. The applied magnetic field $\vec{H}$ is oriented along the $z$ direction, while the saturation magnetization $\vec{M}_s$, far from the wall points in the $-z$ direction for $x \rightarrow -\infty$ and in the $+z$ direction for $x \rightarrow +\infty$. Using spherical coordinates ($r$, $\theta$, $\phi$), the magnetization is expressed as
$\vec{M}_s = M_s(m_x \vec{e_x} + m_y \vec{e_y} + m_z \vec{e_z})$,
with $m_x = \cos\phi\sin\theta$, $m_y = \sin\phi\sin\theta$, and $m_z = \cos\theta$. 

We consider a DW plane located at position $q$ along the $x$ axis. For a Bloch wall, the magnetization profile is described by  $\phi=0$ and
$\theta(x) = \pm 2\arctan\left[\exp\left(\frac{x-q}{\Delta}\right)\right]$ (i.e., $\frac{\partial \theta}{\partial x} = \frac{\sin(\theta)}{\Delta}$)),
where $\Delta = \sqrt{\frac{A}{K_0}}$ is the DW width parameter. The domain wall surface energy is $\sigma_0 = 4\sqrt{AK_0}$.
The energy density can be written:
\begin{equation}
	e(x) = \left( \frac{A}{\Delta^2} + K(x)\right) \frac{1}{\cosh^2\left(\frac{x-q}{\Delta}\right)}
	\label{e_x},
\end{equation}
where $ K(x)=K_0$ for a homogeneous anisotropy.

\subsection{Domain wall pinning by an anisotropy bump}
For the spatial variation of the anisotropy, we consider a central plateau of width $w$ at level $K_1=K_0+ \delta K$, connected to the background value $K_0$  by symmetric linear ramps of length $l$:
\begin{equation}
	K(x) = 
	\begin{cases}
		K_0, & \text{if } x < -\frac{w}{2} - l, \\
		\frac{\delta K}{l} \left( x + \frac{w}{2} \right) + K_1, & \text{if } -\frac{w}{2} - l < x < -\frac{w}{2}, \\
		K_1, & \text{if } -\frac{w}{2} < x < \frac{w}{2}, \\
		\frac{\delta K}{l} \left( \frac{w}{2} - x \right) + K_1, & \text{if } \frac{w}{2} < x < \frac{w}{2} + l, \\
		K_0, & \text{if } x > \frac{w}{2} + l.
	\end{cases}
	\label{eq: anisotropy well}
\end{equation}
(see also Fig.\ref{fig: well_sigma_Hd} (a)).
The step height $\delta K$ is assumed to be sufficiently small so that the DW profile remains unmodified. 
 
The DW surface energy is then obtained by the integration of the domain wall energy density (Eq.~\ref{e_x}) over the entire $x$ axis: 
 \begin{equation}	
 	\sigma_{DW}= \int_{-\infty}^{\infty}e(x)\,dx,
 	\label{sigma_general}
\end{equation}
where the anisotropy variations are given by Eq.~\ref{eq: anisotropy well}. The resulting expression is:
\begin{equation}
	\label{eq: sigma_DW}
	\begin{aligned}
		\sigma_{DW}& ={} \sigma_0
		+ \frac{\Delta^2}{l} \delta K \\ 
		&\times \Bigl[
		\ln\left(1+e^{-\frac{w+2q+2l}{\Delta}}\right)
		- \ln\left(1+e^{-\frac{w+2q}{\Delta}}\right) \\
		&\quad + \ln\left(1+e^{\frac{w-2q+2l}{\Delta}}\right)
		- \ln\left(1+e^{\frac{w-2q}{\Delta}}\right)
		\Bigr],
	\end{aligned}
\end{equation}
which describes the spatial evolution of DW surface energy for two anisotropy step, located at positions $-\frac{w+l}{2}$ and $\frac{w+l}{2}$ (see also Fig.\ref{fig: well_sigma_Hd} (b)). 

For the calculations to follow, it is useful to rewrite this expression as
\begin{equation}
	\label{eq:sigma_DW_2}
	\sigma_{DW} = \frac{\Delta^2}{l} \delta K \ln\left[\frac{c+b}{c+a}\right] + C^{st},
\end{equation}
where $a_1=\cosh(w/\Delta)$, $a_2=\cosh((w+2l)/\Delta)$, and $c = \cosh(2q/\Delta)$, with $a_2>a_1>1$.
Including the Zeeman contribution of the magnetic field $H$, the total energy per surface area becomes:
\begin{equation}
	\sigma_{tot} = \sigma_{DW} + P q,
	\label{sigma_tot}
\end{equation}
where $P=2 \mu_0 M_s H$ is the pressure exerted on the DW by the applied magnetic field.
For simplicity, we introduce the following dimensionless variables: $w/\Delta \rightarrow w'$, $l/\Delta \rightarrow l'$, and $q/\Delta \rightarrow q'$. 
The first derivative of the total energy yields the interaction force per unit surface area $f$ between DW and the anisotropy bump (introducing $s=\sinh(2q')$):
\begin{equation}
	\label{eq: dsigma_DW_sur_dq}
	f=-\frac{\partial \sigma_{tot}}{\Delta \partial q'} = {} -P +2\frac{\delta K}{l'} 
	\left[\frac{s}{c+a_1}-\frac{s}{c+a_2} \right],
\end{equation}
whose spatial variations are reported in Fig.\ref{fig: well_sigma_Hd} (c).

Let us calculate the pinning pressure $P_{pin}$. For the wall to depin, the derivative of $\sigma_{tot}$ must remain negative for all positions. Our procedure therefore consists in computing the second derivative of $\sigma_{tot}$ to identify the position $q'_{max}$ of the maximal interaction force per unit surface area $f_{max}$ between DW and anisotropy bump (corresponding to the maximal slope of $\sigma_{DW}$, see Eq.~\ref{eq: sigma_DW}). 
Then $P_{pin}$ is determined by setting the first derivative of $\sigma_{tot}$ to zero at $q'_{max}$ (i.e.$-P_{pin}+f_{max}=0$), in Eq.~\ref{eq: dsigma_DW_sur_dq}.\\
The second derivative is given by:
\begin{equation}
	\label{eq: d2sigma_DW_sur_dq2}
		\frac{\partial^2 \sigma_{tot}}{\Delta^2 \partial q'^2}  
		= {} 4\frac{\delta K}{l'\Delta} 
		\times \left[\frac{1+a_2c}{(c+a_2)^2}-\frac{1+a_1c}{(c+a_1)^2} \right].
\end{equation}
Setting $\frac{\partial^2 \sigma_{tot}}{\partial q'^2}=0$ leads to:

\begin{equation}
	\label{eq: thirty_deg}
	c^3 -  r c - s = 0,
\end{equation}
where
\begin{equation}
	\label{feq:p_and_q}
	\begin{aligned}
		r &= 2+a_1a_2 =2 + \cosh\!\left(w' + 2l'\right)\cosh\!\left(w'\right), \\
		s &= a_1+a_2 = 2 \cosh (l')\cosh\!\left(w' + l'\right).
	\end{aligned}
\end{equation}
This third-degree polynomial has 3 real roots, only one being larger than 1.
We use the Cardano method to compute it, and get the position $q'=q'_{max}$ corresponding to the maximum interaction between DW and anisotropy bump as:
\begin{equation}
	\label{eq: cos2q}
	\cosh(2q'_{max})=
	2 \sqrt{\frac{r}{3}} \cos \left[ \frac{1}{3} \arctan \left( \frac{\sqrt{4(r/3)^3-s^2}}{s} \right) \right].
\end{equation}

To incorporate this result into the expression of $P_{pin}$, we set $\frac{\partial \sigma_{tot}}{\partial q'}=0$ and substitute $q'=q'_{max}$ in Eq.~\ref{eq: dsigma_DW_sur_dq}.
The pinning pressure then reads
\begin{equation}
	\label{eq: Hd bump}
	\begin{aligned}
		P_{pin} & = \frac{2 \delta K}{l'} \frac{s(a_2-a_1)}{(c+a_1)(c+a_2)}\\
		&= \frac{2 \delta K}{l'}\sinh(l') \frac{2\sinh(w'+l')\sinh(2q'_{max})}{D},
	\end{aligned}
\end{equation}
where
\begin{equation}
	\label{eq: Denominator}
	\begin{aligned}
		D & = \sinh^2(l') + \cosh^2(w'+l') + \cosh^2(2q'_{max})\\ 
		&\quad + 2\cosh(l')\cosh(w'+l')\cosh(2q'_{max}).
	\end{aligned}
\end{equation}

\begin{figure}[t!]
	\includegraphics[width=1\columnwidth]{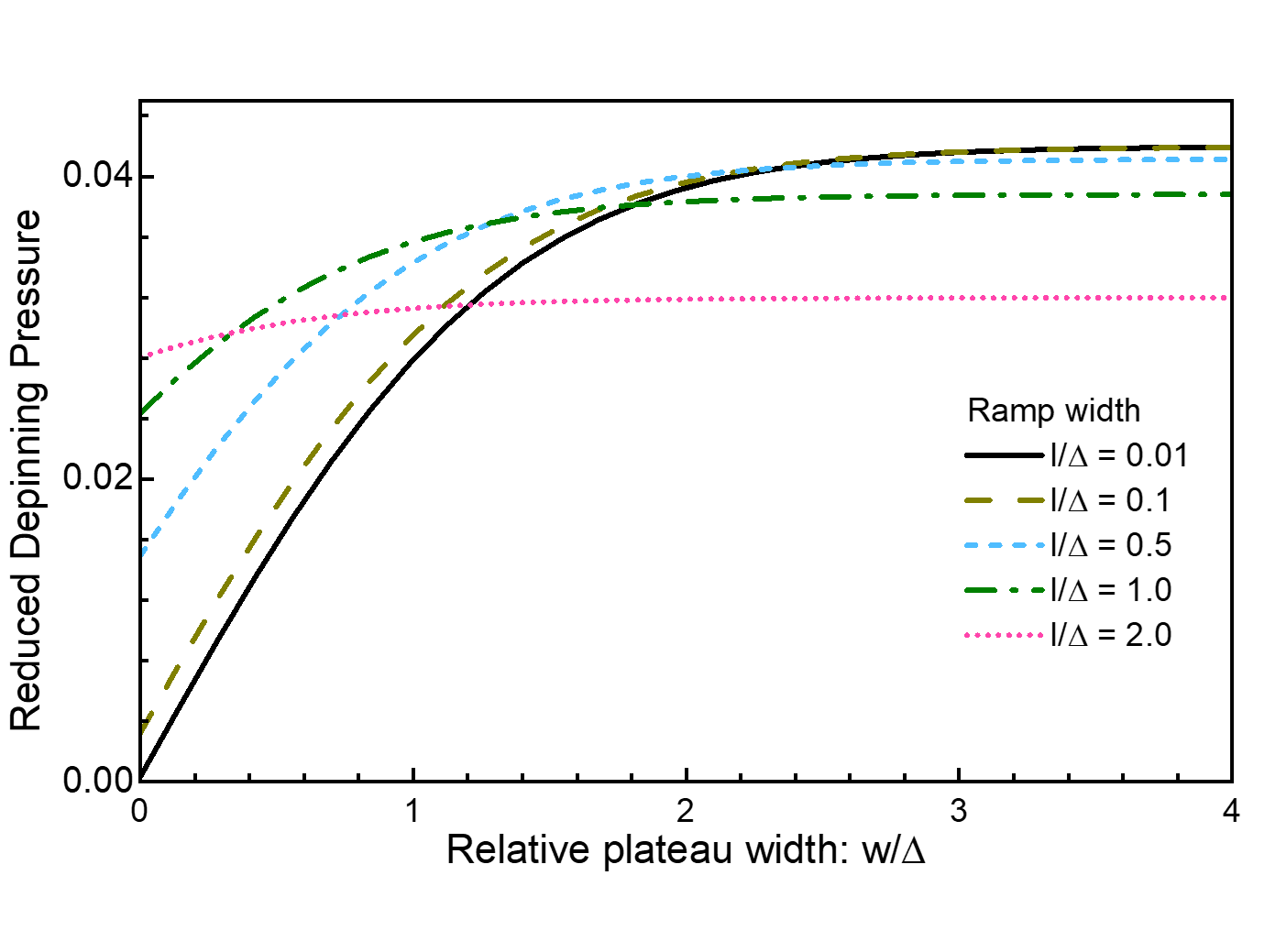}
	\caption{
		{\bf Depinning of a domain wall from  an anisotropy bump.}
		 Reduced depinning pressure $P_{pin}/K_0$, obtained from Eq.~\ref{eq: Hd bump}, as a function of the normalized bump plateau width $w/\Delta$ for different reduced ramp widths $l/\Delta$.
		\label{fig: model 1D depinning}}
\end{figure}

The variations of $P_{pin}$ as a function of the reduced bump plateau width $w/\Delta$ are reported in Fig.~\ref{fig: model 1D depinning}.

To conclude this subsection, we note that for a single anisotropy step, we recover the result of J.~H.~Franken {\it et al.}~\cite{franken_jpcm_2012,franken_natmat_2012}:
\begin{equation}
	P_{pin} = \frac{2 \delta K}{l'}
	\tanh\left(\frac{l'}{2} \right)
	\label{eq: Hd_step}
\end{equation}
Thus, $P_{pin}$ is proportional to the height of the anisotropy step, and increases as the ramp slope $l'=l/\Delta$ decreases. In the limiting of a steep step ($l' \rightarrow 0$), we obtain:
\begin{equation}
	\label{eq: Hd_steep_step}
		P_{pin} \left(l' \rightarrow 0 \right)
	=\delta K,
\end{equation} 
which corresponds to the variation in Zeeman energy resulting from magnetization reversal compensating the anisotropy step. This represents the upper boundary of the pinning pressure. 

\subsection{Phenomenology of domain wall pinning}

\begin{figure}[t!]
	\includegraphics[width=1\columnwidth]{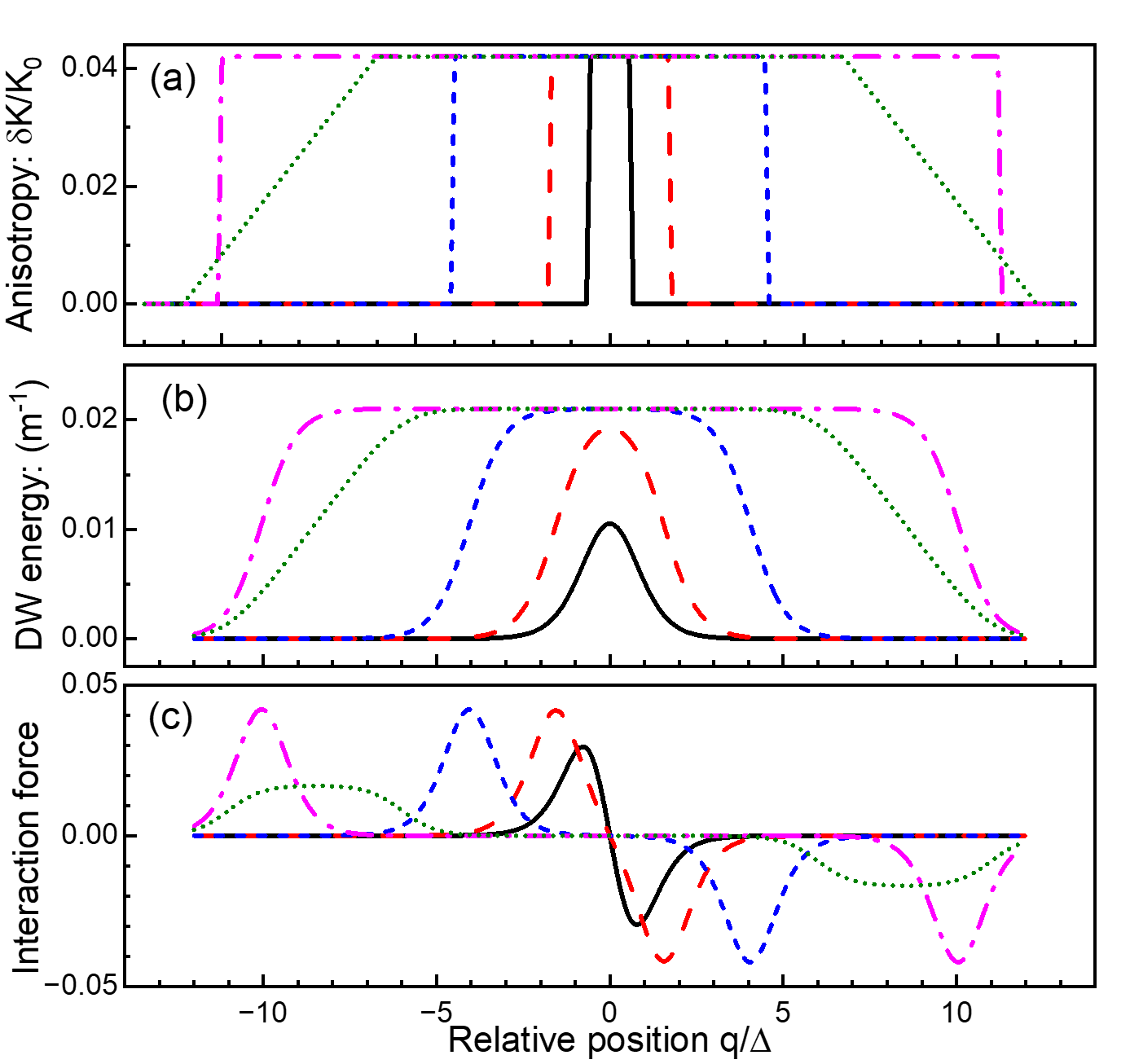}
	\caption{
		{\bf Interaction between a domain wall and an anisotropy bump.}
		(a) Reduced anisotropy profiles $\delta K/K_0$, as defined in Eq.~\ref{eq: anisotropy well}, plotted as a function of the reduced coordinate $q/\Delta$, for a fixed height $\delta K/K_0 = 0.042$ and different reduced plateau ($w'$) and ramp ($l'$) widths. The profiles are represented by: a solid black line ($w'=1$, $l'=0$), a dashed red line ($w'=3$, $l'=0$), a short-dashed blue line ($w'=8$, $l'=0$), a dash-dotted magenta line ($w'=20$, $l'=0$), and a dotted green line ($w'=12$, $l'=5$).
		(b) Reduced domain-wall energy per unit surface area $(\sigma_{DW}-\sigma_0)/(K_0\Delta)$, as defined in Eq.~\ref{eq: sigma_DW}.
		(c) Reduced interaction force per unit surface area $(f+P)/K_0$ between the DW and the anisotropy bump, calculated from Eq.~\ref{eq: dsigma_DW_sur_dq}.
	    \label{fig: well_sigma_Hd}}
\end{figure}

Let us now discuss the interaction between a DW and an anisotropy bump as predicted in Fig.~\ref{fig: well_sigma_Hd}.  
For a sufficiently large total reduced bump width $(w+2l)/\Delta > \pi $, the spatial variations of the DW surface energy $\sigma_{DW}$ and the interaction force $f$ on either side of the bump are independent. 
In the absence of a ramp ($l=0$), the anisotropy steps produce smooth variations in $\sigma_{DW}$ over $q/\Delta \approx \pi$, which defines the DW-bump interaction range $\xi/\Delta \approx \pi$. The attractive and repulsive forces on both sides of the bump (see Fig.~\ref{fig: well_sigma_Hd} (c))  exhibit a constant maximum magnitude $f_{max} = P_{pin} =\delta K$. Introducing a finite ramp width ($l \neq 0$) smooths the variation of $\sigma_{DW}$, reducing $f_{max}$ and increasing $\xi/\Delta$.

In contrast, for a total reduced bump width $(w+2l)/\Delta < \pi $, the opposing contributions of the ascending and descending steps reduce both the amplitude and range of the spatial variations in $\sigma_{DW}$. Consequently, the magnitude of the interaction force and its range are also diminished. In the limit $w/\Delta \rightarrow 0$, the pinning force vanishes ($f_{max} \rightarrow 0$), and the pinning range $\xi/\Delta$ decreases but remains finite.
It is worth noting that the pinning of a DW by an anisotropy well or bump is equivalent, albeit spatially shifted, as both produce the same maximum interaction force.
%




\section{Pinned DW dynamics in two dimensions}
	
In this section, we investigate the variations of DW dynamics as a function of the disorder fluctuation length $b$ (e.g., typical range and size of anisotropy fluctuation). We perform two-dimensional numerical simulations of magnetic field-driven DW motion using the Landau–Lifshitz–Gilbert equation. These simulations include thermal effects and pinning disorder, which is modeled as quenched random fluctuations of perpendicular anisotropy. From the DW dynamics, we extract the depinning parameters and identify distinct pinning regimes as $b$ is varied.			

\subsection{Numerical simulations including disorder and temperature} 

	The LLG equation is solved using MuMax3, a GPU-based micromagnetic finite-difference solver~\cite{vansteenkiste_AIP_2014}.
	The micromagnetic parameters are those of the TmIG film studied in Ref.~\cite{jeudy_prbl_2026}: saturation magnetization $M_s = 11.1~\mathrm{kA/m}$, uniaxial anisotropy $K_u=11.6~\mathrm{kJ/m^3} $, effective anisotropy $K_{eff}=K_u - \mu_0 M_s^2/2= 3.86~\mathrm{kA/m}$, exchange stiffness constant $A=3.5~\mathrm{pJ/m} $, gyromagnetic factor $g = 1.63$, and damping constant $\alpha= 0.02$.  
	The simulation cell size is ($5~\mathrm{nm}$) in both the $x$ and $y$ directions, significantly smaller than the DW width parameter ($\Delta = \sqrt{A/K_{eff}} = 30.1~\mathrm{nm}$). This ensures accurate resolution of magnetization texture within the DW.
	The	simulation box dimensions are $L_x L_y L_z = 2.56~\mathrm{\mu m} \times 10.24~\mathrm{\mu m} \times 15~\mathrm{nm}$, corresponding to a grid of $512 \times 2048 \times 1$ cells. These dimensions were chosen to prevent the DW from reaching the box edges along the $x$-direction due to roughness, while maximizing the DW length along the $y$-axis to avoid finite-size effects, which can otherwise block DW motion.
	Periodic boundary conditions are used in the $y$ direction.
	
	To model disorder, we introduce a Voronoi tessellation with varying cell size parameter $b$ and random uniaxial anisotropy following a normal distribution of width $\delta K$, which was randomly assigned to the Voronoi cells. To explore  pinning strength and range on length scales both smaller and larger than $\Delta$, we varied the relative anisotropy amplitude $\delta K/K_u$ from $0.5~\mathrm{\%}$ to $12~\mathrm{\%}$, and the cell size $b$ from $20$ to $500~\mathrm{nm}$, respectively.
	The temperature was set to either $T=0~\mathrm{K}$ or $T=293~\mathrm{K}$, to inhibit or enable thermally activated processes, respectively.
	
	
	An initially flat DW was placed parallel to the $y-z$ plane separating two regions with opposite magnetization ($M_z=M_s$ for $x<L_x/2$ and $M_z=-M_s$ for $x>L_x/2$). 
	The magnetic field is applied along the $z$-direction to drive the DW in the $x>0$ direction. The mean DW displacement was deduced from the mean magnetization $x=(L_x/2)(1+M_z/M_s)$. The reference frame was translated along the $x$-direction during the motion in order to maintain the DW's average position close to $L_x/2$.  
	To ensure observation of steady creep and depinning DW motion~\cite{jeudy_prbl_2026}, simulations were run for $5-30~\mathrm{\mu s}$, much larger than typical values reported in the literature~\cite{van_de_wiele_PRB_2012,moretti_PRB_2017,herranen_PRL_2019}. The velocity was deduced from the slope of the DW mean displacement versus time in the steady regime. 
	\subsection{DW profile and disorder cell size}
	
	\begin{figure*}	
		\includegraphics[scale=0.5]{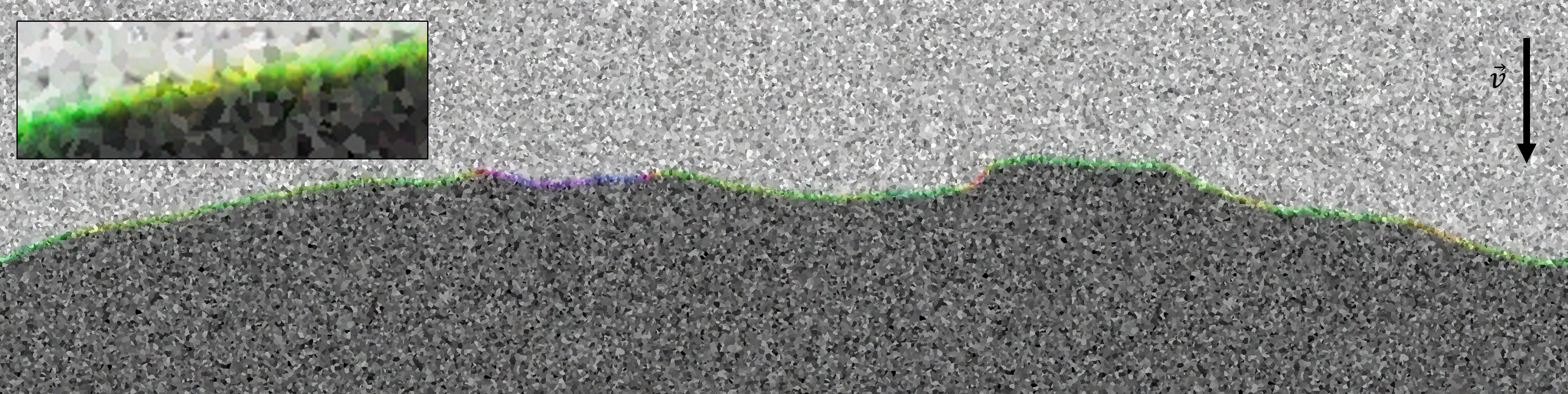}		
		\includegraphics[scale=0.5]{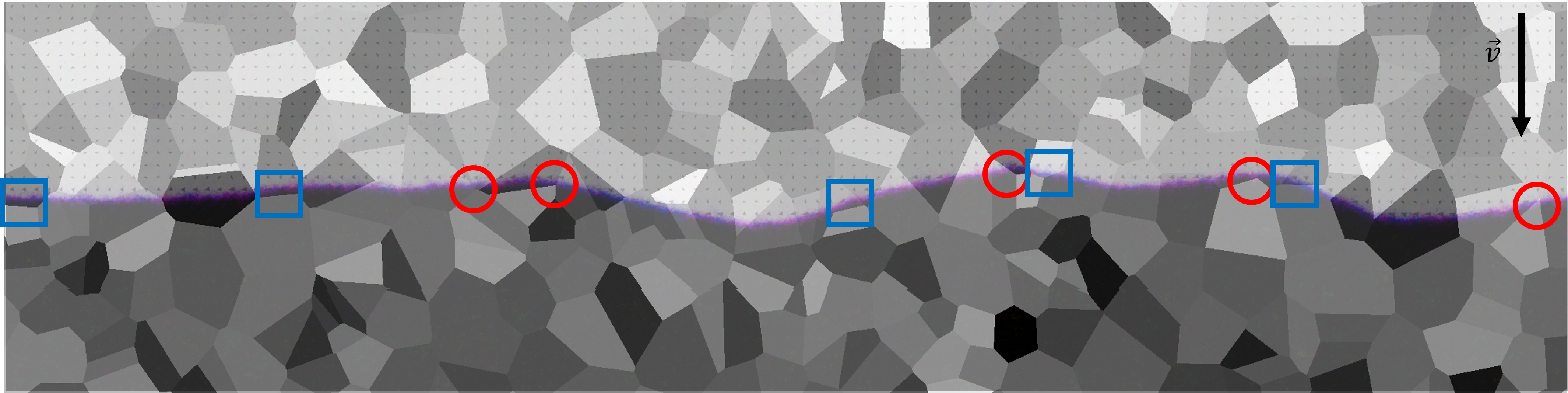}		
		\caption{\textbf{Domain wall shape and pinning disorder}.
			Typical images (size: $L_x \times L_y=2.56 \times 10.24~\mathrm{\mu m}^2$) of DW lines driven by perpendicular magnetic field in the direction indicated by the arrows, over fluctuations of anisotropy modeled by a Voronoi tessellation of distribution width  $\delta K/K_u= 4.2~\mathrm{\%}$  and different cell size parameters $b$. The brightness of the Voronoi cells increases as $K_u$ increases. 
			Top image: $b=20~\mathrm{nm}$, $\mu_0 H=0.30~\mathrm{mT}$. Inset: zoom detailing the DW and Voronoi cells (size: $L_x \times L_y=0.24 \times 0.72~\mathrm{\mu m}^2$). 
			Bottom image: $b=300~\mathrm{nm}$, $\mu_0 H=0.395~\mathrm{mT}$, $t=10~\mathrm{\mu s}$. The blue square and red circles indicate the position of effective pinning centers, corresponding to anisotropy steps and closely packed edges of Voronoi cells. 
		} 
		\label{fig: DW shape}
	\end{figure*}
	
	Profiles of pinned DW moving through disorder produced by Voronoi tessellation are shown in Fig.~\ref{fig: DW shape} for two Voronoi cell sizes $b=20~\mathrm{nm}$ and $300~\mathrm{nm}$.
	For the smallest size, $b=20~\mathrm{nm}$ ($<\pi \Delta$),  the DW presents a rough profile as expected for collective pinning. 
	For the largest size, $b=300~\mathrm{nm}$ ($ \gg \pi \Delta$), only a small portion of the DW length is effectively pinned by the disorder. The Voronoi tessellation produces two main types of effective pinning sites: (i) anisotropy steps and (ii) regions where the edges of Voronoi cells are closely packed. Notably, the density per unit surface area of sites effectively pinning the DW (often referred to as the "density of pinning centers") is significantly lower than $1/b^2$. Between the most widely spaced pinning sites, the domain wall (DW) is curved, reflecting the competition between DW elasticity and magnetic pressure. This suggests that the DW is not collectively pinned along its entire length, and that the DW-disorder interaction cannot be fully described within the generic framework of disordered elastic systems~\cite{chauve_2000,agoritsas_physicaB_12}. This topic is discussed in detail in the next section.
	
	\subsection{Dynamical regimes} 
	
	\begin{figure*}
		\includegraphics[scale=0.80]{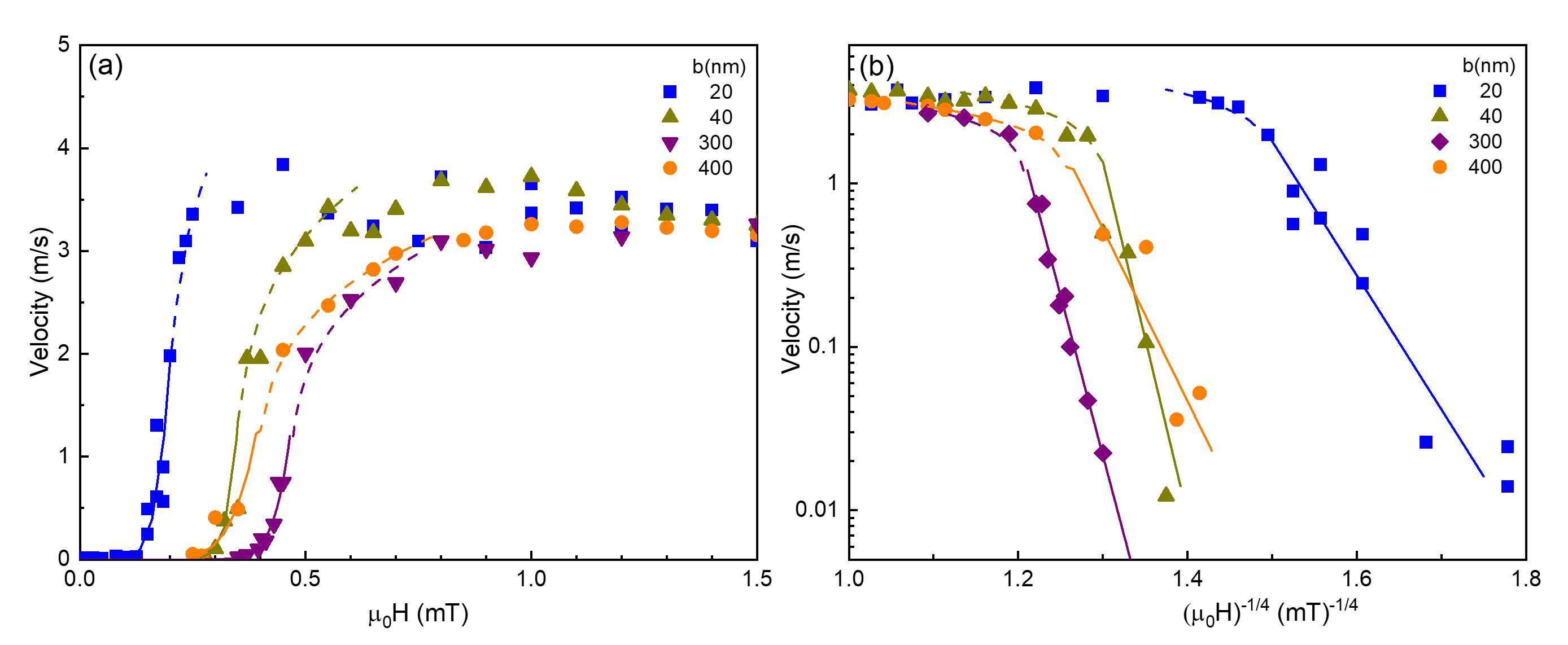}
		\caption{\textbf{Domain wall dynamics for different Voronoi cell size}. (a) DW velocity versus magnetic field ($\mu_0 H$) showing DW depinning and the crossover to the flow regimes. (b) Same curves presented in log scale versus $(\mu_0 H)^{-1/4}$ revealing the creep regime.
			In (a) and (b), the solid and dash lines represent the predictions for the creep (Eq.~\ref{eq: creep}) and depinning (Eq.~\ref{eq: depinning}) regimes, respectively. $T=293~\mathrm{K}$, and $\delta K/K_u=~\mathrm{4.2\%}$. The curve corresponding to $b=300~\mathrm{nm}$ is taken from Ref.~\cite{jeudy_prbl_2026}} 
		\label{fig: DW_velocity}		
	\end{figure*} 

	The simulated velocities are shown in Fig.~\ref{fig: DW_velocity}, for a constant anisotropy fluctuation ($\delta K/K_u=~\mathrm{4.2\%}$), and different Voronoi cell size ranging from $b=20~\mathrm{nm}$ to $b=400~\mathrm{nm}$. As it can be observed, the curves present pinned and flow regimes. Above $\mu_0 H= 1.4~\mathrm{mT}$, the curves collapse, reflecting a free DW motion (independent of disorder), as extensively discussed in Ref~\cite{jeudy_prbl_2026}.  At lower drive,  the curves present the usual sigmoid characterizing the cross-over between the creep and depinning~\cite{jeudy_PRB_2018_DW_pinning} and are sensitive to the value of $b$.  
	Increasing $b$ from  $20$ to $300~\mathrm{nm}$ shifts the sigmoid towards higher fields. Conversely, when the disorder length scale becomes larger than $\pi \Delta$ (e.g., $b=300~\mathrm{nm}$, and $b=400~\mathrm{nm}$), the sigmoid shifts toward lower fields.

To analyze more quantitatively this non-monotoneous variation, we use the self-consistent description~\cite{diaz_PRB_2017_depinning,jeudy_PRB_2018_DW_pinning} of DW velocity for the creep ($H<H_d$):
\begin{equation}
	\label{eq: creep}
	v(H)=v(H_d)\exp \left(-\frac{k_B T_d}{k_B T}\left[\left(\frac{H}{H_d}\right)^{-\mu}-1 \right] \right)	 		
\end{equation}
and depinning ($H \gtrsim H_d$) regimes
\begin{equation}
	\label{eq: depinning}
	v(H)=\frac{v(H_d)}{x_0}\left(\frac{T_d}{T}\right)	^{\psi}\left(\frac{H-H_d}{H_d}\right)^\beta.
\end{equation}
In Eqs.~\ref{eq: creep} and \ref{eq: depinning}, $\mu=0.25$, $\beta=0.25$, and  $\psi=0.15$ are universal critical exponents and $x_0=0.65$ a universal constant~\cite{diaz_PRB_2017_depinning,jeudy_PRB_2018_DW_pinning}. 
$H_d$ is the depinning field, $k_B T_d$ the characteristic height of effective pinning barrier, and $v(H_d)$ the velocity at depinning threshold. 
The simultaneous fit of Eqs.~\ref{eq: creep} and \ref{eq: depinning}, with $H_d,v(H_d)$, and $T_d$ as only free parameters, are reported in Fig.~\ref{fig: DW_velocity} and present a rather good agreement with the simulated velocity curves for the creep and depinning motion (even for the largest values of $b$). 

\subsection{Different pinning regimes.} 

\begin{figure*}
	\includegraphics[scale=0.80]{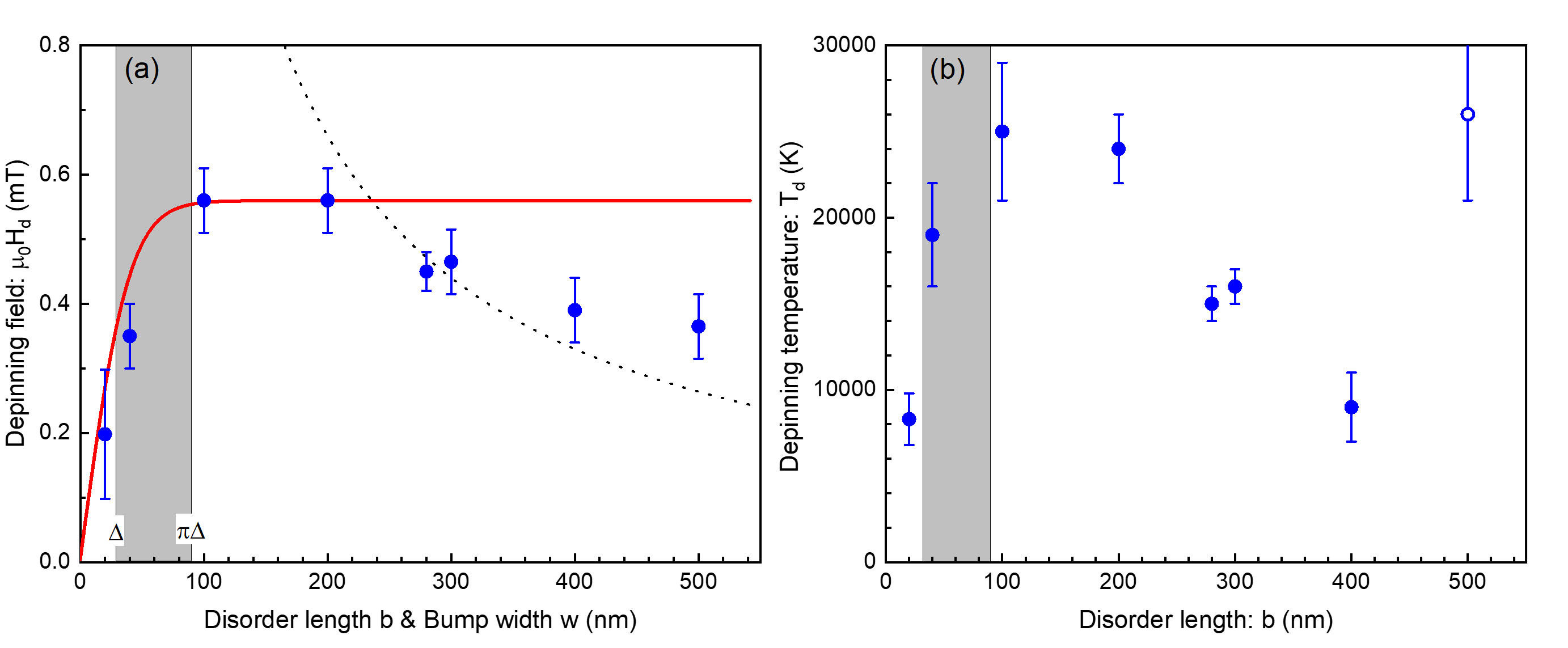}
	\caption{\textbf{Collective depinning pressure and temperature.} 
		(a) Depinning field $\mu_0 H_d$ as a function of the Voronoi cell size $b$ (blue circles) obtained from 2D numerical simulations and the bump width $w$ (red solid line), predicted by the 1D model [Eq.~\ref{eq: Hd bump}] for a ramp width $l=0$. 
		For comparison with the numerical results, the 1D prediction for ($\mu_0 H_d$) was rescaled by a factor of approximately seven, to match the numerical maximum . No rescaling was applied to $b$ or $w$. The dashed line corresponds to the prediction for the crossover between collective and individual pinning (see Eq.~\ref{eq: depinning_pressure_individual})).
		(b) Depinning temperature obtained from 2D numerical simulations. The large $T_d$-value obtained for $b=500nm$ (empty symbol) reflects a crossover to individual pinning, as discussed in the following.
		$T=293~\mathrm{K}$, and $\delta K/K_u=~\mathrm{4.2\%}$
		\label{fig:Depinning_parameters}		
	} 		
\end{figure*} 

The variations of the depinning parameters $\mu_0 H_d$ and $T_d$, with the disorder length scale (Voronoi cell size $b$) are reported in Fig.~\ref{fig:Depinning_parameters}. Both $\mu_0 H_d$ and $T_d$, increase strongly with $b$ for $b<\pi \Delta$ ($=90.2~\mathrm{nm}$), until reaching a plateau ($\pi \Delta <b <3\pi \Delta$). Beyond the plateau, $\mu_0 H_d$ and $T_d$ decrease, while $T_d$ exhibits a sharp increase at $b=500~\mathrm{nm}$. Those non-monotonous variations suggest a crossover between different pinning regimes.

A first qualitative understanding of the different pinning regimes can be gained by comparing the dependence of $\mu_0 H_d$ on the Voronoi cell size $b$ and bump width $w$ (Eq.~\ref{eq: Hd bump}), predicted by the 2D simulation and 1D calculation, respectively. This comparison is shown in Fig.~\ref{fig:Depinning_parameters} a, where the horizontal scales $b$ and $w$ are not rescaled. The depinning field $\mu_0 H_d$ was rescaled to account for the fact that the 1D model assumes pinning along the entire DW length while only a small fraction of the DW length is effectively pinned by disorder in the 2D simulation (see Fig.~\ref{fig: DW shape}). 
The rescaling was performed on the plateau (range $\pi \Delta <b < 3\pi \Delta$) using the ratio between the 1D ($\mu_0 H_{d} \approx 4~\mathrm{mT}$ (see Fig.~\ref{fig: well_sigma_Hd}) and 2D ($\mu_0 H_{d} \approx 0.56~\mathrm{mT}$) predictions. 
Their ratio ($\approx 7$) reflects that only a small fraction of DW length is effectively pinned, which is consistent with the simulation image reported for $b=300~\mathrm{nm}$ in Fig.~\ref{fig: DW shape}. 

Let us now discuss the different pinning regimes. 
As it can be seen in Fig.~\ref{fig:Depinning_parameters} (a), the shape of 1D and 2D predictions are similar in the range $b,w <3\pi \Delta$. Therefore, the strong increase of the DW-disorder interaction strength (i.e. of $\mu_0 H_d$) observed in the 2D simulation, can be attributed to finite size effects associated to the increase of the disorder fluctuation length-scales within the DW width ($\pi \Delta$), as revealed by the 1D calculation. Increasing the size of the defects within the DW increases the DW-disorder interaction. 
Then, the maximum pinning is reached when the disorder fluctuations length-scale becomes larger than the DW width, suggesting that neighboring pinning fluctuations of disorder act independently on the DW (as the two steps of a bump become independent in the 1D model). Therefore, for $b \gtrsim \pi \Delta$, DW finite width effect should not play an important role on the value of $\mu_0 H_d$. 

For $b > 3\pi \Delta$, the 1D and 2D predictions become different. The simulated $\mu_0 H_d$ decreases slowly from $0.56$ to $0.36~\mathrm{mT}$ for $b$ increasing from $200~\mathrm{nm}$ to $500~\mathrm{nm}$. Understanding the origin of this variation requires a more quantitative analysis, as discussed in the next section.  


\section{DW-disorder interaction} 

This section examines the anatomy of DW pinning. By comparing the predictions of 2D simulations with analytical 1D calculations, we distinguish contributions to the DW-disorder interaction strength originating from the local pinning, from the collective effects, arising from the competition between multiple pinning along a DW line and DW elasticity. 	

\subsection{Modeling collective and local DW pinning}

Following the DW scaling model of depinning proposed in Refs. ~\onlinecite{lemerle_PRL_1998_domainwall_creep, gehanne_PRR_2020}, let us consider the deformation $u$ of a DW segment length $L$. The free energy is the sum of three terms $F(u,L,H)=F_{elas}+F_{pin}+F_H$, which can be written:
\begin{equation}
	\label{eq: energy}
	F(u,L,H)=\sigma t\frac{u^2}{L} -f_{pin} \frac{u}{b} \sqrt{u L}-P tLu,
\end{equation}
where $f_{pin}$ is the local pinning force.
Here, it is interesting to introduce the local depinning pressure $P_{pin}=f_{pin}/(bt)$, which can be identified to the depinning pressure introduced the one-dimension model of DW-disorder interaction (see Eq.~\ref{eq: Hd bump}). The relation 
$F_{elas} \sim F_{pin}$ defines the Larkin length: 
\begin{equation}
	\label{eq: Larkin length}
	L_c^3 \sim \xi\left(\frac{\sigma}{P_{pin}}\right)^{2},
\end{equation}
where $\xi$ is the range of local DW-disorder interaction. For a DW segment of length $L<L_c$, elasticity dominates over local pinning, whereas for $L>L_c$ the DW is soft enough to adapt to the pinning landscape. Moreover, the collective pinning model is expected to hold only if the characteristic length of disorder fluctuation $b$ remains significantly smaller than $L_c$. Indeed, when $b > L_c$, the collective pinning picture breaks down and the DW is expected to be pinned by individual independent pinning centers. 
The range of $b$-values corresponding to the crossover between collective and individual can be therefore estimated from the condition $b\lesssim L_c \lesssim 2b$, which leads to:
\begin{equation}
	\label{eq: collective individual}
	\sigma \left(\frac{\xi}{b^3} \right)^{1/2} \gtrsim 	P_{pin} \gtrsim  \sigma \left(\frac{\xi}{(2b)^3} \right)^{1/2}.
\end{equation}

Let us now discuss DW depinning.
The depinning condition $F_{elas} (u\approx \xi, L\approx L_c) \sim F_H (u\approx \xi, L\approx L_c, H=H_d)$ leads to the following scaling between the collective ($P_d$) and local ($P_{pin}$) depinning pressure: 
\begin{equation}
	\label{eq: depinning_pressure}
	P_d \sim \left(\frac{\xi}{\sigma}\right)^{1/3} P_{pin}^{4/3}.
\end{equation}
Moreover, assuming $k_BT_d \sim F_{pin}$ leads to the scaling relations for the pinning range: 
\begin{equation}
	\label{eq: pinning range}
	\xi \sim \left(\frac{k_BT_d}{t}\right)^{2/3} \left(\frac{1}{\sigma P_d}\right)^{1/3},
\end{equation}
and the local depinning pressure:
\begin{equation}
	\label{eq: pinning pressure}
	P_{pin} \sim \frac{1}{\xi} \left(\frac{P_d k_BT_d}{t} \right)^{1/2}.
\end{equation}
Therefore, Eqs.~\ref{eq: pinning range} and \ref{eq: pinning pressure} show how the local range and strengh of DW-disorder interaction can be inferred from the depinning parameters $H_d$ and $T_d$ accessible through DW dynamics and the micromagnetic parameters ($\sigma$ and $M_s$). Moreover, it is important to compare depinning with and without collective effects. The condition $P_d < P_{pin}$ and Eq.~\ref{eq: pinning range} yield  $P_{pin}>\sigma/\xi$. Assuming $P_{pin} \approx \delta K$, $\xi \approx \pi \Delta$, with $\Delta = \sqrt{A/K_{eff}}$ and $\sigma \approx 4\sqrt{AK_{eff}}$, we obtain that anisotropy fluctuations are smaller than the effective anisotropy ($\delta K<K_{eff}$), which is expected provided that $K_u=K_{eff}+\mu_0 M_s^2/2$ is sufficiently large. Therefore, the collective effects should help to depin DWs ($P_d<P_{pin}$).

\subsection{Thermal and elasticity effects on collective depinning}

\begin{figure*}
	\includegraphics[width=1.\columnwidth]{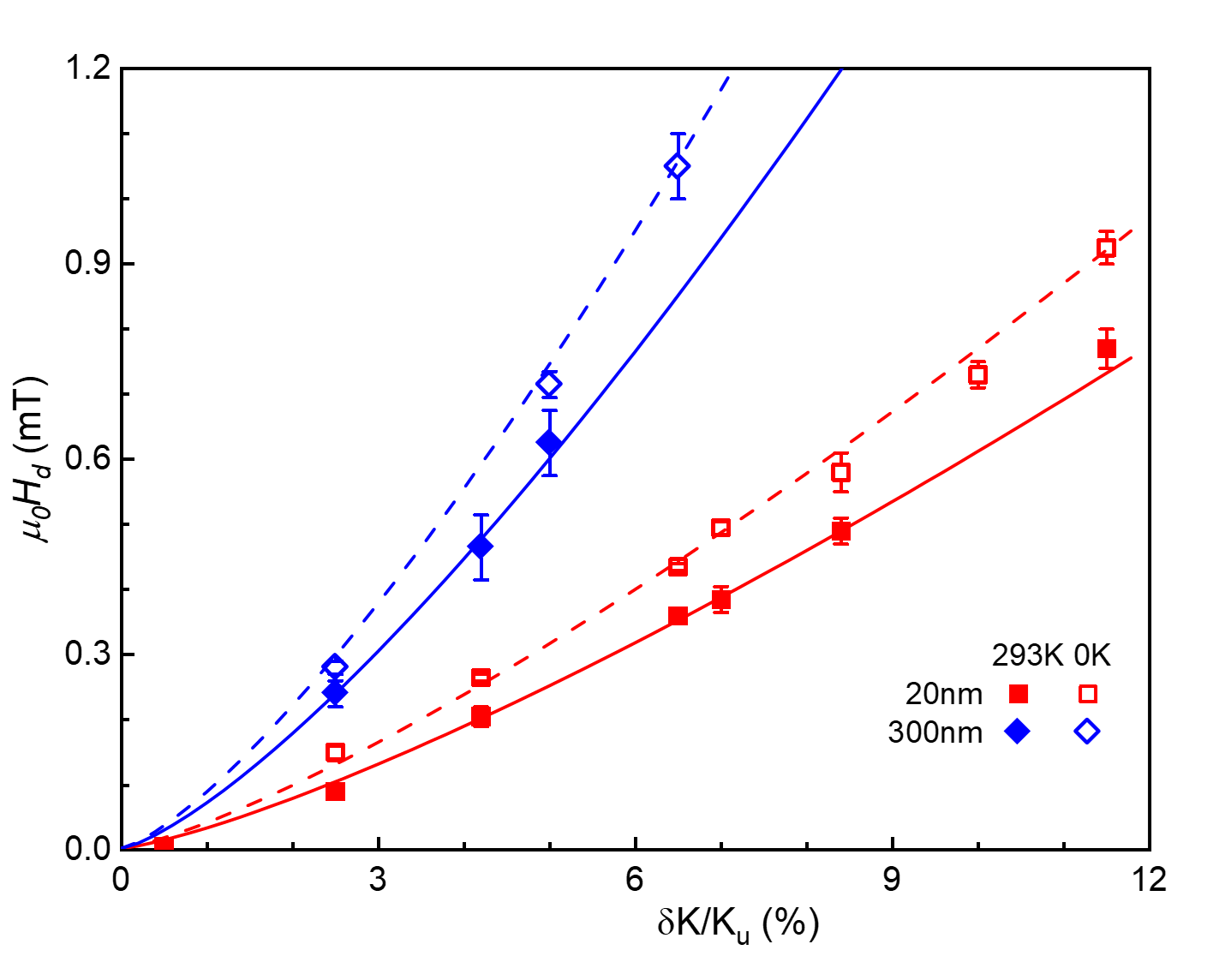}
	\caption{\textbf{Thermal and elasticity effects on DW depinning} 
		Depinning field $\mu_0 H_d$ versus relative anisotropy fluctuation  amplitude $\delta K/K_u$,  for fixed values of the length scale of disorder fluctuations ($b= 20, 300~\mathrm{nm}$) at $0~\mathrm{K}$ and $293~\mathrm{K}$. The power law variations $\mu_0 H_d \sim \delta K^{4/3}$ (see the solid lines), reflects the contribution of DW elasticity to depinning.
	} 
	\label{Fig_dynamics_elasticity}		
\end{figure*}
In order to explore the collective pinning and thermal effects on DW depinning, we performed simulations with fixed disorder fluctuation lengths ($b=20,300~\mathrm{nm}$) for zero and room temperature ($T=293~\mathrm{K}$) and varying fluctuation amplitudes $\delta K$. 
To reduce the simulation time, we did not simulate the whole velocity curves. Instead, we determined $\mu_0 H_d$ (or equivalently $P_d$) and $T_d$ by fitting Eqs.~\ref{eq: creep} and~\ref{eq: depinning}, as reported in Fig.~\ref{fig: DW_velocity}. We restrict ourself to the study of $P_d$, which was deduced from the DW velocity jump (from $v<0.5~\mathrm{m/s}$ to $v>1-2~\mathrm{m/s}$) at the depinning. The results are reported in Fig.~\ref{Fig_dynamics_elasticity}. As it can be observed, all the variations of $P_d$ for both temperatures and disorder fluctuation lengths are in agreement with a power law variation. The global fit of the four curves in Fig.~\ref{Fig_dynamics_elasticity} with a power law  $P_d=a \delta K^{c}$, where the exponent $d$ is a shared free parameter and the prefactor $a$ free parameter, leads to $d=1.29 \pm 0.04$. This exponent is compatible with the expected power law  $P_d  \sim \delta K^{4/3}$, which reflects the combined contribution of the local pinning $P_{pin} \sim \delta K$ (see Eq.~\ref{eq: Hd bump}) and the elasticity (see Eq.~\ref{eq: depinning_pressure}).
Therefore, the 2D simulations evidence the collective contribution on DW pinning expected for in the weak pinning limit~\cite{agoritsas_physicaB_12}).

For $b=300~\mathrm{nm}$, the fitted prefactors $a(0~\mathrm{K})=0.085$, $a(293~\mathrm{K})=0.070$ are close to the prediction of Eq.~\ref{eq: depinning_pressure}: $a \approx (\xi/\sigma)^{1/3}=0.059~\mathrm{m/J^{1/3}}$ with $\xi=\pi \Delta$, thus suggesting a pinning range $\xi=\pi \Delta$ and strength $P_{pin}=\delta K$.  
The values obtained for $b=20~\mathrm{nm}$ ($a(0~\mathrm{K})=0.040 \pm 0.003$, and $a(293~\mathrm{K})=0.031 \pm 0.003$) are significantly smaller, which is compatible with a pinning range smaller than $\pi \Delta$ and strength lower than $\delta K$, for $b<\pi \Delta$ (as discussed in section X ).

Moreover, thermal activation has only a modest effect on DW depinning (see Fig.~\ref{Fig_dynamics_elasticity}). Compared with the corresponding zero-temperature values, the depinning prefactor \(a\) decreases by approximately $20~\mathrm{\%}$ at room temperature.
This reduction in the depinning pressure $P_d$ or $P_{pin}$, which is related to the DW width (see Fig.~\ref{fig: well_sigma_Hd} and Fig.~\ref{fig:Depinning_parameters}(a)), suggests that the disorder landscapes experienced by the DW with and without thermal activation are very similar.
The mean squared thermal displacement of the DW, $\langle u_{\mathrm{th}}^2\rangle$, can be estimated from the balance between the elastic energy and thermal energy~\cite{chen_prb_1995} (cite Kolton),
$\sigma \langle u_{\mathrm{th}}^2\rangle/L_c \sim k_B T$
whereas the depinning condition gives
$F_\mathrm{{elas}} (u\approx \xi, L\approx L_c) \sim k_BT_d$.
Combining these relations yields
$\langle u_{th}\rangle \sim \xi \sqrt{T/T_d}$.
For $T_d=8000-25000~\mathrm{K}$ (see Fig.~\ref{fig:Depinning_parameters}), this gives $\langle u_{\mathrm{th}} \rangle \sim 0.11-0.19 \xi $ at room temperature.
Thus, thermally activated DW fluctuations are expected to remain significanlty smaller than the pinning range, ($\xi\approx\pi\Delta$).

\subsection{Anatomy of local DW-disorder interaction}
\begin{figure*}
	\includegraphics[scale=0.8]{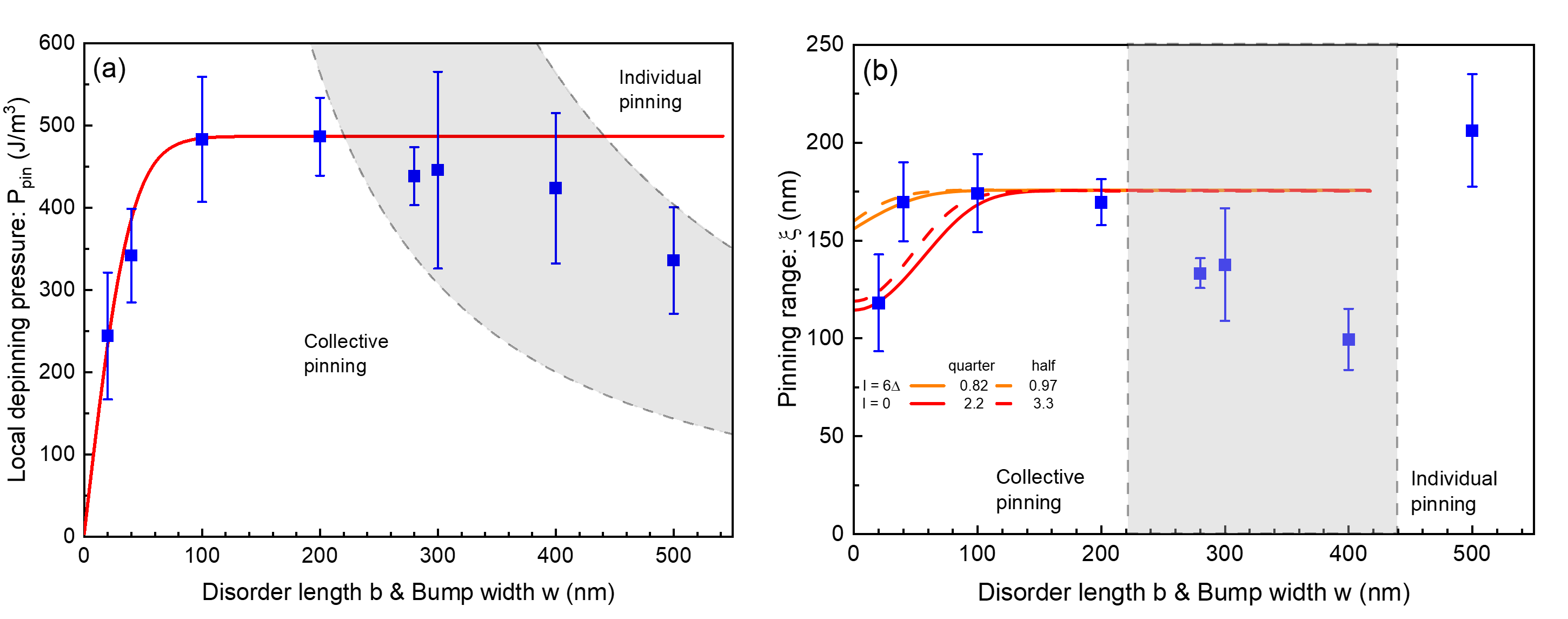}
	\caption{\textbf{Local depinning pressure and pinning range.} 
		Comparison between the prediction of the 1D model (red solid lines) and 2D simulations (blue squares). 
		(a) Local depinning pressure $P_{pin}$ versus disorder fluctuation length $b$ and bump width $w$. The maximum value of $P_{pin}$ deduced from 2D simulations and Eq.~\ref{eq: pinning pressure} was rescaled by a factor $1.6$ to match the plateau of the 1D model (corresponding to $P_{pin}=\delta K=487~\mathrm{J/m^3}$)
		The shaded area indicates the crossover between collective and individual pinning (see Eq.~\ref{eq: collective individual}).
		(b) Pinning range $\xi$ versus $b$ and $w$. The 2D prediction is deduced from the simulation and the scaling relation of Eq.~\ref{eq: pinning range}. The 1D prediction is estimated from the full width at half (dashed lines) and quarter (solid lines) maximum of the pinning force (see Fig. \ref{fig: well_sigma_Hd} (c) and Eq.\ref{eq: dsigma_DW_sur_dq}) for ramp widths $l=0$ (red color) and $l=6 \Delta$ (orange color). The scaling factors for $\xi$ are indicated in the legend. No rescaling was applied to $b$ or $w$. The boundaries ($b=L_c/2= 220~\mathrm{nm}$ and $L_c=440~\mathrm{nm}$) of the shaded area in Fig. (b) correspond to the intersection of the 1D prediction for $P_{pin}$ and the shaded area in Fig. (a). $T=293~\mathrm{K}$, and $\delta K/K_u=~\mathrm{4.2\%}$.} 
	\label{Fig_Fig_anatomy}		
\end{figure*}
Let us now discuss the variation of the local pinning strength and range with the correlation length of the disorder $b$. 
Fig.~\ref{Fig_Fig_anatomy} (a) reports a comparison between the predicted local depinning pressure $P_{pin}$ of the 1D analytical model (see Eq.~\ref{eq: Hd bump}) and the 2D simulation, deduced from the variation of the depinning parameters shown in~Fig.\ref{fig:Depinning_parameters} and the scaling relations Eqs.~\ref{eq: pinning range} and~\ref{eq: pinning pressure}. Only a factor ($=1.58$) was used to adjust the maximum values of the 2D prediction to the plateau of the 1D prediction.  Fig.~\ref{Fig_Fig_anatomy} (a) also indicates the regions (see the gray area) of the crossover between collective and individual pinning, deduced from Eq.~\ref{eq: collective individual}. 

Moreover, for the pinning range shown in Fig.~\ref{Fig_Fig_anatomy} (b), we used Eq.~\ref{eq: pinning range} and different scaling factors to adjust the plateau of the 2D simulation to $\pi \Delta$. For the 1D predictions, we have determined the full width at half (quarter) maximum of the interaction force per unit surface area $f$  (see Eq.~\ref{eq: dsigma_DW_sur_dq}). 

The comparison between the 1D and 2D predictions reported in Fig.~\ref{Fig_Fig_anatomy} reveals both the anatomy of local DW-disorder interaction and a crossover between collective and individual pinning. 
As it can be observed (see Fig.~\ref{Fig_Fig_anatomy} (a)), the 2D and 1D predictions for $P_{pin}$ show a very good agreement in the collective pinning region ($b<220~\mathrm{nm}$).
In the range $0<b<\pi \Delta$, reducing $b$ decreases the pinning strength below $\delta K$, and the pinning range below $\pi \Delta$. In the framework of the 1D prediction, reduction of the pinning force is associated to the opposite contribution of the step down and step up of the bump within the DW. Similarly in the 2D simulation, local random amplitude (up and down) fluctuations of disorder at scale smaller than the DW width are expected to reduce DW-disorder interaction strength. For the 1D model, the variation of $\xi$ with the ramp width and the force magnitude at which we determine $\xi$ see Fig.~\ref{Fig_Fig_anatomy} (b)) suggests than the pinning range is very sensitive to local fluctuation of pinning disorder and to the DW width.  
Note that for $b \rightarrow 0$, $P_{pin} \rightarrow 0$ while $\xi$ remains finite due to the finite DW width. 

In the range $\pi \Delta <b \lesssim L_c/2$, the pinning range ($\xi \approx \pi \Delta$) and strength ($P_{pin} \approx \delta K$) remain constant. The DW is essentially pinned by local anisotropy increases of the random pinning landscape. The same local pinning mechanism should hold for  $b > L_c/2$.

In the range $b\lesssim L_c \lesssim 2b$, we observe a crossover between collective and individual pinning. Indeed, Fig.~\ref{Fig_Fig_anatomy} shows that, as $b$ is increased, there is a growing gap between the 1D and 2D predictions for $P_{pin}$ and $\xi$ suggesting that the elastic model becomes less and less relevant to describe DW pinning. However the 2D predictions for $P_{pin}$ remain not too far from the 1D predictions suggesting a domination of collective over individual pinning (The straightening (bending) of DW between nearby (distant) pinning centers, observed in Fig.~\ref{fig: DW shape} for $b=300~\mathrm{nm}$, suggests a combined contribution of collective and individual pinning).) 

In the crossover regime, the dependence of the depinning pressure $P_d$ on disorder fluctuation length $b$ can be derived using scaling arguments analogous to those developed for vortices in superconductors~\cite{blatter_prl_2004,koshelev_prb_2011_strong_pinning}. 
For individual pinning, the pinning energy in Eq.~\ref{eq: energy} can be replaced by a linear term: $F_{pin}=-f_{pin}u$. At the crossover between collective and individual pinning, the average number of pinning defects in the pinned surface area $uL$ should be of the order of unity:
\begin{equation}
	\frac{uL}{b^2} \approx 1.
\end{equation}
Balancing the elastic and pinning energy ($F_{elas} \sim F_{pin}$) 
defines the pinning length:
\begin{equation} 
	L^2 \sim \sigma t b^2/f_{pin}.
\end{equation} 
Additionally, the relation $F_{pin} \sim F_{H}$ yields the depinning pressure: 
\begin{equation}
	\label{eq: depinning_pressure_individual}
	P_d \sim \left(\frac{f_{pin}}{t}\right)^{3/2} \frac{1}{\sigma^{1/2}b}.
\end{equation}
The scaling prediction ($P_d \sim 1/b$) is reported in Fig.~\ref{fig:Depinning_parameters} and aligns reasonably well with the results of our two-dimensional simulations. This agreement supports the existence of a crossover between collective (weak) and individual (strong) pinning regimes.

%

\section{Conclusion.} 
In this work, we investigate the evolution of the local DW-disorder interaction as a function of the range and strength of disorder fluctuations. We demonstrate the role of collective pinning and identify a crossover to individual pinning, thereby providing a comprehensive understanding of the underlying pinning mechanisms. Theoretically, we establish a quantitative link between DW dynamics and disorder characteristics, which had previously been hypothesized but not rigorously demonstrated~\cite{jeudy_PRB_2018_DW_pinning,gehanne_PRR_2020,balan_apl_2023}. 

Our findings have significant implications for understanding the origin of weak pinning and for comparing pinning properties across different materials. Given that anisotropy fluctuations are expected to scale as a fraction of the uniaxial anisotropy $K_u$, our work suggests a potential correlation between the depinning pressure and  $K_u$. Furthermore, our results indicate that magnetic materials with a sufficiently low density of defects (i.e., large disorder fluctuation ranges) are likely to exhibit individual pinning effects, which should be relevant for Iron garnet films~\cite{jeudy_prbl_2026}.

More broadly, this work provides a framework for comparing pinning properties across different materials, deepening our understanding of how disorder influences DW dynamics. These insights are particularly relevant for the design and optimization of spintronic devices, where controlling pinning behavior is critical.

	\begin{acknowledgments}
The authors would like to thank Javier Curiale for fruitful discussions, and Alejandro Kolton and Ezequiel Ferrero for their comments and suggestions. This work has been supported by the French National Research Agency under the project ’DeMIuRGe’ ANR-22-CE30-0014. 
		
	\end{acknowledgments}

\bibliography{refs_Walker,refs_simul,refs_creep_DMI}

\end{document}